\documentclass[twocolumn]{aastex631}

\newcommand{\msun}{M_\odot}
\newcommand{\mdot}{\dot{m}}

\usepackage{xcolor}

\newcommand{\jk}[1]{\textcolor{blue}{#1}}

\usepackage{amsmath}
\usepackage{graphicx}
\usepackage{booktabs}
\graphicspath{figures}
\usepackage{tabularray}
\usepackage[T1]{fontenc}
\usepackage{CJK}

\begin{document}
\begin{CJK*}{UTF8}{gbsn}

\title{Spectra and Polarimetry of Accretion Disks with Geometrically Thick Envelopes:\\ Postprocessing Near-Eddington \texttt{AthenaK} Accretion Simulations}

\author[0000-0003-0685-3525]{Chris Nagele}
\affiliation{Department of Physics and Astronomy, 
Johns Hopkins University, 
Baltimore MD 21218}

\author[0000-0002-2995-7717]{Julian H. Krolik}
\affiliation{Department of Physics and Astronomy, 
Johns Hopkins University, 
Baltimore MD 21218}

\author[0000-0003-0232-0879]{Lizhong Zhang (张力中)}
\affiliation{Department of Astronomy and Columbia Astrophysics Laboratory, Columbia University, New York, NY 10027, USA}

\author[0000-0002-8676-425X]{Brooks E. Kinch}
\affiliation{Department of Mechanical Engineering and Applied Mechanics, 
University of Pennsylvania, 
Philadelphia $PA$ 19104}

\author[0000-0002-2942-8399]{Jeremy D. Schnittman }
\affiliation{Gravitational Astrophysics Lab, NASA Goddard Space Flight Center, Greenbelt MD 20771}

\begin{abstract}

Recent radiation general relativistic magnetohydrodynamics simulations of
accretion onto stellar-mass black holes \citep{Zhang2025ApJ...995...26Z} have cast light on the dynamics and time variability of such systems. We use data from these simulations to calculate their spectral and polarization properties by a post-processing
method comprising two mutually-consistent radiation transfer codes:
a global Monte Carlo calculation for optically thin regions, and, in optically thick regions, a 1D Feautrier solver applied to disk columns in which ionization and thermal balance determine the frequency-dependent opacity and emissivity in each vertical cell. 
For each of four near-Eddington cases differing in magnetic field configuration and/or black hole spin, we study five snapshots.  All four spectra are dominated by a Compton-broadened quasi-thermal component peaking around 1-3~keV; this component improves the fit to X-ray binary (XRB) and ultraluminous X-ray source (ULX) soft state spectra.
The spectral shape is nearly insensitive to viewing angle, despite the integrated flux changing by an order of magnitude or more. This effect blurs the boundary between the XRB and ULX populations.
Dipolar magnetic field accretion systems can be distinguished from those with quadrupolar fields in two ways: by the presence (dipolar) or absence (quadrupolar) of a steep hard X-ray power-law component, or by their polarization, weak (dipolar) or strong (quadrupolar). 
The ultrasoft state observed spectrum and polarization of Cygnus X-3 closely match our predictions for a quadrupolar magnetic field, but in the soft state they resemble our predictions for a dipolar field, suggesting that spectral states could be influenced by magnetic geometry.

\end{abstract}


\section{Introduction} \label{sec:intro}

Accretion disks around black holes (BHs) in the radiatively efficient regime have long been thought to be optically thick and geometrically thin, and many simulations of such accretion disks have been run \citep[e.g.][]{Noble_2009}. As the accretion rate increases towards the Eddington rate, however, the flow is thought to become geometrically thick, as the radiation force pushes vertically outwards from the midplane. Simulating geometrically thick disks in this regime requires both general relativistic magnetohydrodynamics (GRMHD) and radiation transfer. Until recently, it was possible to run only non-relativistic angle-dependent radiative MHD simulations \citep{Jiang2014ApJ...796..106J,Huang2023ApJ...945...57H,Mills2024ApJ...974..166M} or radiative GRMHD with the M1 closure 
\citep{Sadowski2013MNRAS.429.3533S,McKinney2014MNRAS.441.3177M,Fragile2014ApJ...796...22F,Utsumi2022ApJ...935...26U,Liska2022ApJ...935L...1L,Liska2023ApJ...944L..48L,Fragile+2023}. Recently, however, \citet{Zhang2025ApJ...995...26Z,Zhang2026arXiv260305588Z} were able to simulate accretion flows with angle-dependent radiation GRMHD simulations. In this work, we discuss the observational signatures of those simulations. 
Despite the radiation transfer embedded in these simulations, their frequency-integrated intensity obtained assuming an underlying blackbody spectrum (whose temperature is defined by $T_r \equiv (\bar{J}/a_{\rm SB})^{1/4}$, where $\bar{J}$ is the is the zeroth angular moment of the
fluid-frame intensity) precludes these simulations from making predictions of spectra at locations outside the thermalization photosphere.  To bridge that gap, in this paper we will use a post-processing method employing detailed atomic and radiation physics to predict the outgoing spectrum with high spectral resolution.

Unlike GRMHD simulations, radiation GRMHD simulations are often not scale free with regards to black hole mass (although stellar mass black holes with fully ionized inner accretion flows are scale free over some portion of the disk), and the simulations we consider here all had black holes masses of $M_{\rm BH}=10\;\msun$ and accretion rates $\mdot \equiv \dot{M}/\dot{M_{\rm Edd}} \approx 1$ where $\dot{M_{\rm Edd}}$ is the Eddington accretion rate. There are two observational categories related to this black hole mass: X-ray binaries \citep[XRBs,][]{Remillard_2006} and ultra-luminous X-ray sources \citep[ULXs,][]{Kaaret2017ARA&A..55..303K}. We will compare our predicted spectra to observations of XRBs and ULXs.

We describe the underlying simulations and post-processing in Sec. \ref{sec:methods}. We describe our 
principal
results in Sec. \ref{sec:results}. In Sec. \ref{sec:discussion}, we discuss our broadband spectra in the context of observed populations, and our polarized spectra in the context of IXPE observations of Cygnus X-3. We also comment on implications for the X-ray weakness of little red dots (LRDs) and highlight comparisons with previous work on the subject of Near/Super Eddington spectra. Finally, we conclude in Sec. \ref{sec:conclusion}.

\section{Methods} \label{sec:methods}

\subsection{Simulation} \label{sec:methods_athena}

\begin{figure*}
\centering
\includegraphics[width=\linewidth]{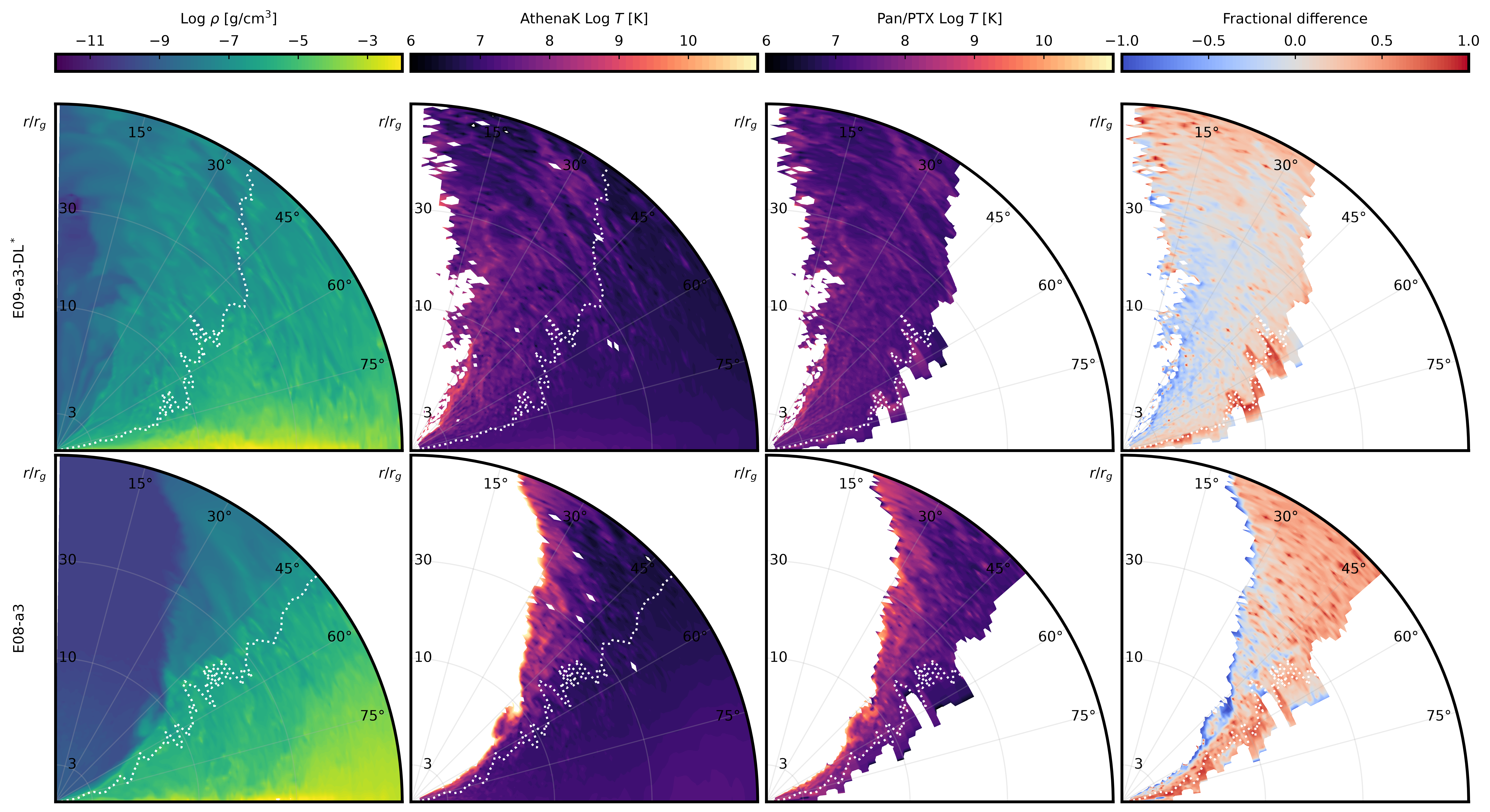}
    \caption{Azimuthal slices for properties of two simulations, the E09-a3-DL$^*$ simulation (top) and the E08-a3 simulation (bottom).  In all panels, the photosphere is shown by a dotted white curve. Columns are, from left to right, density, \texttt{AthenaK} gas temperature, \texttt{Pandurata/PTransX} gas temperature, and their fractional difference $(T_P - T_A)/(T_P + T_A)$.  Where the last is blue, $T_P < T_A$, and where it is red, $T_P > T_A$. In 
    the two right-most panels, the \texttt{PTransX} columns can be seen beneath the white dotted line. Each \texttt{PTransX} column spans $10^\circ$ on its own grid, but 
    the contrast between that grid and the \texttt{Pandurata} grid
    can cause
    plotting distortions in the columns' angular length of $\pm 2^\circ$.}
    \label{fig:Tcomp}
\end{figure*}

The simulations analyzed here were performed with \texttt{AthenaK} \citep{Stone2026ApJS..283...27S}, a GPU-accelerated, exascale-oriented successor to 
\texttt{Athena++} \citep{Stone2020ApJS..249....4S} that includes the radiation GRMHD module introduced in \citet{White2023ApJ...949..103W}. In these calculations, \texttt{AthenaK}  evolves the coupled three-dimensional GRMHD conservation laws for mass, energy, momentum, and magnetic flux in a fixed Kerr spacetime, together with a time-dependent, frequency-integrated relativistic radiative transfer equation for the angle-dependent specific intensity. 
The simulations use Cartesian Kerr-Schild coordinates and employ a second-order Runge-Kutta integrator, HLLE fluxes, PPM4 reconstruction for GRMHD variables, and PLM reconstruction for radiation transport.
Because this version of \texttt{AthenaK} is frequency-integrated, the gray approximation is made with regard to both the opacities and emissivities. Electron scattering is the main source of opacity at temperatures expected in the accretion disks of stellar mass BHs ($T\sim 10^7$ K), but free-free also contributes, and both of these processes are included (as well as the corresponding emissivities, Eq.~\ref{Eq:source_term}). 
Transitions involving a bound state do not contribute at these temperatures because the gas is often fully ionized.

We post-process the four near-Eddington simulations from \citet{Zhang2025ApJ...995...26Z}, described in detail in \citet{Zhang2026arXiv260305588Z}. These papers used the following nomenclature for the four simulations:
\begin{align}
    &\rm E09-a3-DL \nonumber \\ \nonumber
    &\rm E07-a3-DL \\ \nonumber
    &\rm E08-a3 \\ \nonumber
    &\rm E08-a9 
\end{align}
where the first number indicates the accretion rate in Eddington units, so that E09 corresponds to $\mdot=0.9$, the second number indicates the black hole spin, either $a=0.3$ or $a=0.9375$, and DL stands for "double loop", indicating an initial quadrupolar magnetic field.  Those without the -DL suffix had an initial dipolar field.
An initial dipolar magnetic field geometry maximizes the net vertical magnetic flux in the inner disk, while an initial quadrupolar field minimizes it, so the two configurations can also be thought of as with and without net vertical flux, respectively. We adopt one minor alteration in nomenclature, and will refer to the E09-a3-DL simulation from \citet{Zhang2025ApJ...995...26Z} as E09-a3-DL$^*$, where the asterisk indicates that the magnetic field in this simulation underwent a polarity breaking\footnote{``Polarity Breaking" signifies a break in symmetry between regions of opposite vertical magnetic field polarity.  The E09-a3-DL$^*$ run begins with a higher accretion rate than the E07-a3-DL run, but the two have very similar accretion rates at late times.}. In addition, we will sometimes employ the shorthand of referring to the E08-a3 and E08-a9 simulations as the dipolar simulations and the E09-a3-DL$^*$ and the E07-a3-DL simulations as the quadrupolar simulations.
All simulations have $M=10\,\msun$. For each simulation, we post-process five snapshots: the final snapshot of the simulation and four previous snapshots separated by $t=2500\;[GM/c^3] \approx 0.1 \;s$.

\subsection{Post-processing} \label{sec:methods_post}

Our post-processing method has been described in detail in recent papers \citep{Nagele+2026a,Nagele+2026b,Nagele2026arXiv260903140N}. In this section, we give an overview of the procedure and describe changes made specifically for use on \texttt{AthenaK} data. The post-processing makes use of two radiative transfer codes, \texttt{Pandurata} \citep{Schnittman_2013b}, a 3D relativistic Monte Carlo code which we use in the optically thin corona, and \texttt{PTransX} \citep{Kinch_2019}, a 1D Feautrier solver which we use in the optically thick disk. These two regions are separated by the scattering photosphere (white dotted line in Fig. \ref{fig:Tcomp}), found by integrating the Thomson opacity along lines of constant $\theta$, beginning from the pole and stopping where $\tau_T = 1$. Each code provides the radiative boundary condition at the photosphere for the other, and we iterate back and forth between them until the system has converged.

The treatment of polarization is identical to previous papers \citep{Schnittman2009ApJ...701.1175S,Schnittman2010ApJ...712..908S,Schnittman_2013b}, with the polarization degree and angle defined as follows:
\begin{equation}
    \label{Eq:PD}
    PD = \sqrt{\bigg(\frac{Q}{I}\bigg)^2 + \bigg(\frac{U}{I}\bigg)^2}
\end{equation}
\begin{equation}
    \label{Eq:PA}
    PA = \frac{1}{2} {\rm atan2} \bigg(\frac{Q}{I},\frac{U}{I} \bigg)
\end{equation}
where $I$ is the intensity, and $Q$ and $U$ are the Stokes parameters corresponding to linear polarization. The polarization angle is defined such that ``vertical polarization" and $PA$ = 90$^\circ$ both mean that the electromagnetic wave's electric field is parallel to 
the 
rotation axis of the accretion disk

\begin{figure}
\includegraphics[width=\linewidth]{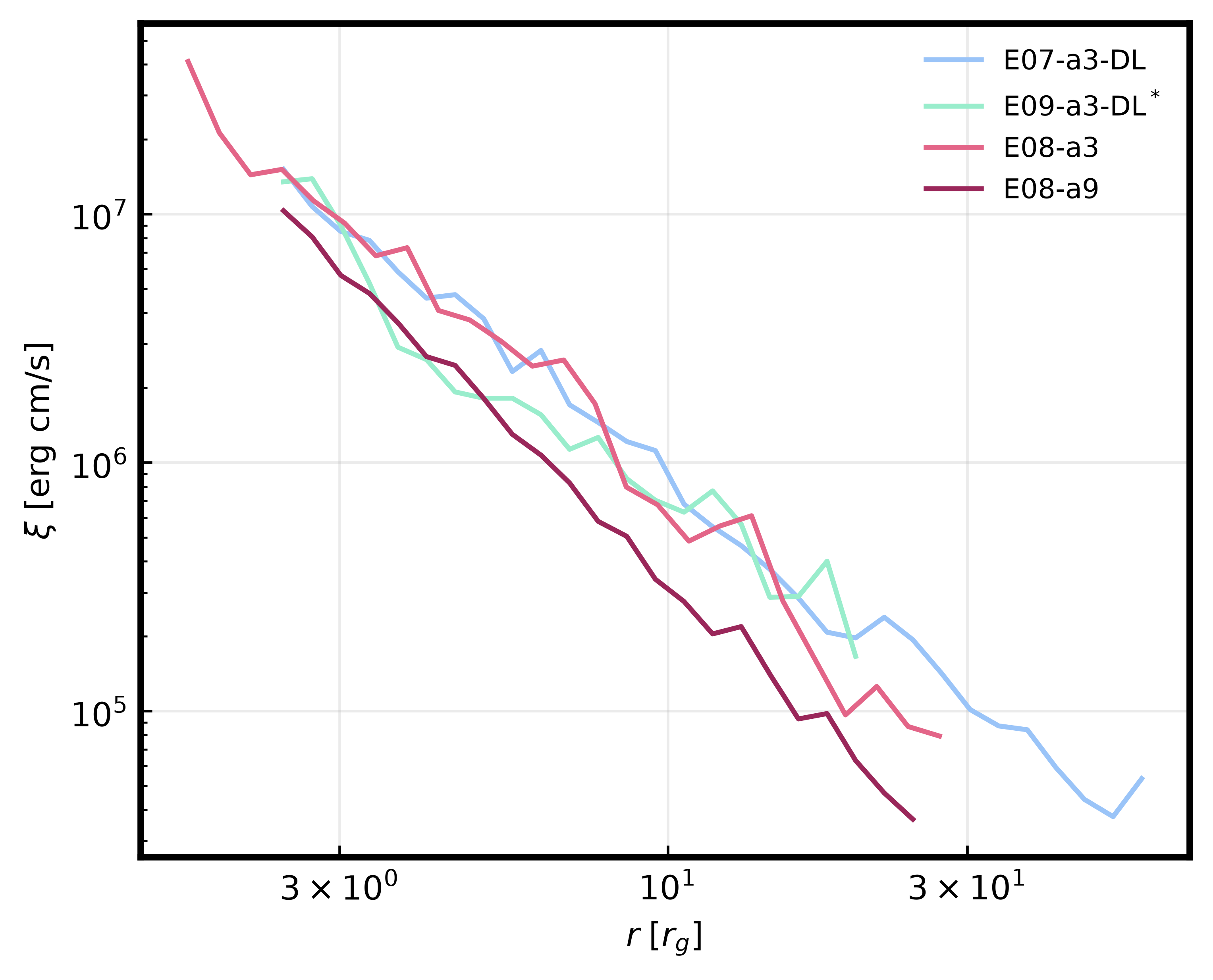}
    \caption{Radial dependence of the ionization parameter for the final snapshot of each of the four cases (different colors). In each of these simulations, the disk is in the 'fully ionized' regime at all radii. }
    \label{fig:Xir}
\end{figure}

\begin{figure*}
\includegraphics[width=\linewidth]{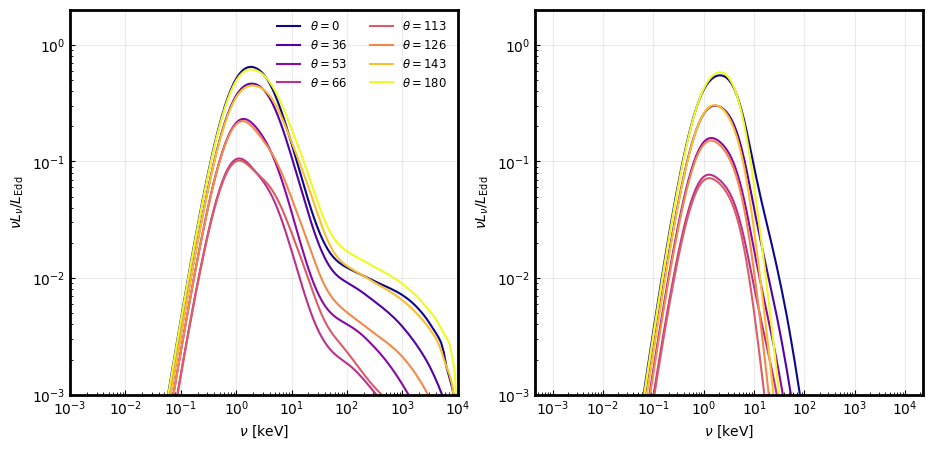}
    \caption{Polar viewing angle dependence of the observed spectra for the E08-a3 simulation (left panel) and the E09-a3-DL$^*$ simulation (right panel).}
    \label{fig:nuLnu_polar}
\end{figure*}

The remainder of this subsection will be devoted to the special modifications necessary to work with \texttt{AthenaK} data.  These have to do with spatial coordinates, identification of the thermalization surface, and the local ``cooling function".
\texttt{AthenaK} uses Cartesian Kerr-Schild coordinates, but we first convert all snapshots to spherical Boyer-Lindquist coordinates 
(note that all times reported in this paper 
are labeled with the simulation's Kerr-Schild time in order to enable straightforward comparison to the simulation papers, even though their Boyer-Lindquist times would be slightly different).
For the spherical grid, we use $r\in (r_{\rm horizon},100)$ with 150 logarithmically spaced bins\footnote{Our unit of length is $r_g \equiv GM/c^2$.}, $\theta\in(0,\pi)$ with 124 linearly spaced bins and $\phi \in [0,2\pi)$ with 240 linearly spaced bins. We conduct the 3D radiative transfer calculations (\texttt{Pandurata}) on this grid, and we perform 1D radiative transfer calculations (\texttt{PTransX}) along curves of constant $\theta$ for a subset of photospheric patches: every 4th cell in radius and every 2/4/8/16th cell in azimuth for $r<2.5/3.5/15/100\;r_g$. 

In previous papers, we iteratively searched for the extent of the thermal region in each column, but that is unnecessary here because 
\texttt{AthenaK} has both a gas temperature and a radiation temperature.  This additional information permits
three definitions of the thermal core, and all of them are in good agreement: a) the \citet{Nagele+2026a} procedure; b) $|(T_r-T_g)/(T_r+T_g)| \jk{<} 0.01$; and c) $>10^\circ$ beneath the photosphere. We chose option c) for ease of implementation and interpretation. Sections of the disk where the column has an extent less than $20^\circ$ are treated as whole slabs 
\footnote{For us, a slab is a polar column centered on a $\theta$ coordinate line and bounded by photosphere. A whole slab is one that runs from the top to the bottom photosphere; a cleaved slab is one that runs from one of the photospheres to the boundary of the thermal core.}. All other columns contain two cleaved slabs, where the interior boundary condition is specified by the \texttt{AthenaK} net flux across that boundary in the fluid frame. With these definitions, each snapshot in this paper contains $500-1000$ distinct slabs.

\texttt{HARM3d} \citep{Noble_2009}, which we have post-processed in previous papers \citep{Nagele+2026a,Nagele+2026b,Nagele2026arXiv260903140N}, has an explicit cooling function in the equation of stress-energy conservation.  In \texttt{AthenaK}, this term is computed by solving
the full radiative transfer problem with the fluid frame bolometric source function: 
\begin{align}
\label{Eq:source_term}
\bar{j}
=
\rho \kappa_{\mathrm{P}}
\left(\frac{a_{\mathrm{r}} T_{\mathrm{g}}^{4}}{4\pi} - \bar{J}\right)
&+
\rho \kappa_{\mathrm{T}} \bar{J}\,
\frac{4 k_{\mathrm{B}}\left(T_{\mathrm{g}}-T_{\mathrm{r}}\right)}
     {m_{\mathrm{e}}c^{2}}
\notag\\
&\quad + \rho(\kappa_R+\kappa_T)\bar{J},
\end{align}
and 
the bolometric scattering coefficient:
\begin{align}
    \bar{\chi} = \rho(\kappa_R+\kappa_T).
\end{align} 
Here $\bar{J}$ is the radiation energy density  and the radiation temperature $T_{\mathrm{r}} \equiv \left(\bar{J}/a_{\mathrm{r}}\right)^{1/4}$; $a_{\rm r}$ is $4/c$ times the Stefan-Boltzmann constant. The first term in the source function gives the net increase in radiation energy density due to thermal emission and absorption, 
the second term accounts for Compton energy exchange between radiation and gas in the non-relativistic limit, 
and the third term gives the contribution from isotropic redistribution by scattering events.
The first two terms of the source function play the role of the cooling function which we used in our previous post-processing of \texttt{HARM3d}.

\section{Results} \label{sec:results}

\begin{figure*}
\includegraphics[width=\linewidth]{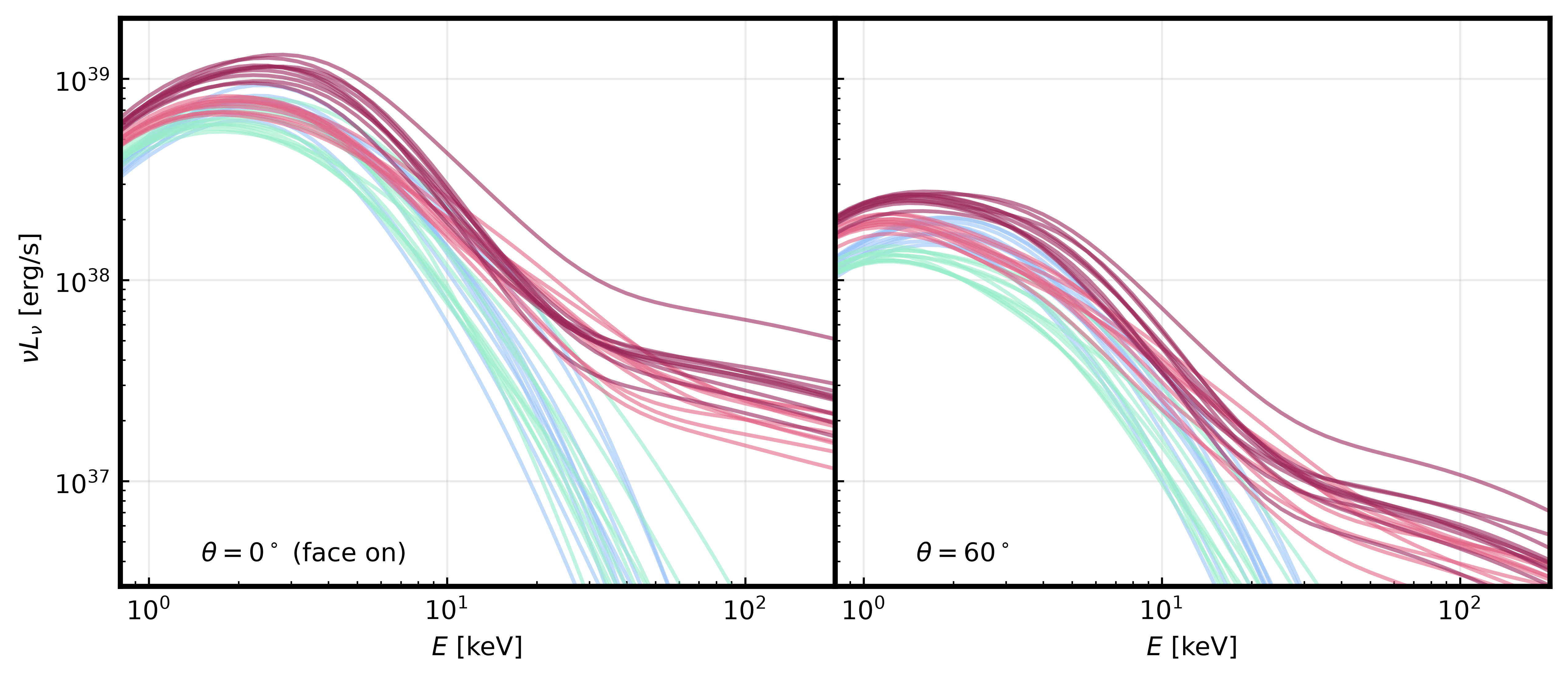}
    \caption{Azimuthally averaged line of sight spectra for a face on view (left panel) and an inclined view (right panel). There are ten lines of each color (cf. Fig. \ref{fig:Xir}), corresponding to the two hemispheres for each of the five simulations snapshots separated by $t=2500$ M. }
    \label{fig:spectra}
\end{figure*}

\begin{figure}
\includegraphics[width=\linewidth]{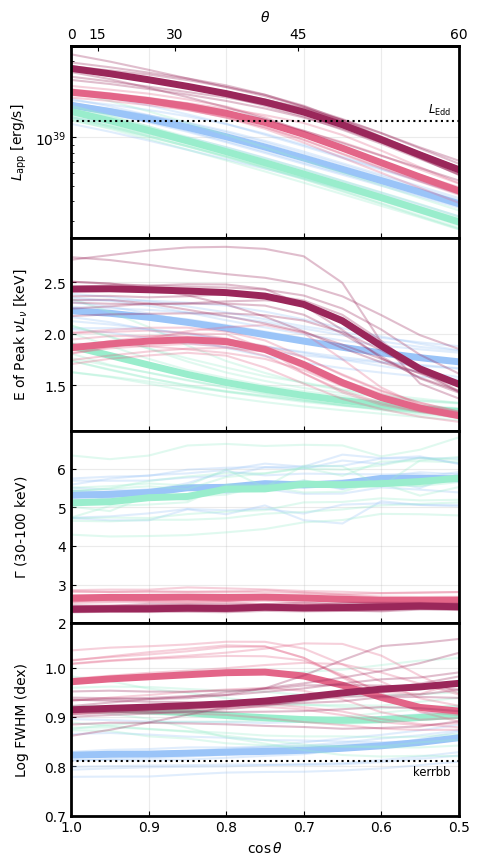}
    \caption{A summary of the spectral properties for each observed spectrum as a function of polar viewing angle (for each snapshot and hemisphere, faded lines, and their average, thick lines): apparent bolometric luminosity (the horizontal dotted line is $L_{\rm Edd}$), energy of the $\nu L_\nu$ peak, photon index of the power law, and FWHM (note that a blackbody spectrum has FWHM $\approx0.55$ dex and a typical kerrbb spectrum has FWHM $\approx0.81$ dex, although it can go as high as 0.9 for extremely high spins).}
    \label{fig:properties}
\end{figure}

\subsection{Thermodynamics and ionization state} \label{sec:results_therm}

We use different radiation transfer methods inside and outside the disk photosphere because the most relevant physical mechanisms change across that surface.  This important boundary is shown in all the panels of Figure~\ref{fig:Tcomp}. However, its precise location fluctuates considerably over time, especially in the simulations with quadrupolar magnetic field.

The panels of Figure~\ref{fig:Tcomp} show azimuthal slices of density and temperature for two
snapshots taken from different simulations.
Where both are calculated (i.e., outside thermal equilibrium regions), there is generally good agreement between the post-processed temperature and the \texttt{AthenaK} temperature:
the fractional difference is less than $50\%$ for 89\% and 67\%  of the volume, for the E09-a3-DL$^*$ run and the E08-a3 run, respectively. Note that the inital guess for the post-processed temperature was constant throughout the disk and corona.
There are two 
regions with notable disagreements: the very low density regions of the corona, which have colder post-processed temperatures; and the disk atmosphere near the photosphere, which generally has hotter post-processed temperatures. 
Both arise from approximations in \texttt{AthenaK}'s treatment of energy transfer in Compton scattering.
The first can be understood as an
underestimate of Compton cooling in the hottest cells: in \texttt{AthenaK}, the source term is $\propto k_B (T_g - T_r)/(m_e c^2)$, which is valid only when $k_B T_g/(m_e c^2) \ll 1$, whereas in the highly-relativistic limit it is $\propto [k_B T_g/(m_e c^2)]^2$.
The second difference, hotter post-processed disk temperatures, is due to 
AthenaK's use of $T_r$ to calibrate Compton recoil rather than the Compton temperature $T_C$.  In AthenaK, $T_r$ is a measure of radiation energy density, whereas $T_C$ is a measure of the radiation's characteristic photon energy (by definition, $T_r$ is the lowest possible temperature for a given radiation energy density). Our
post-processing includes non-thermal photons at energies far above any temperatures in the simulation,
and their presence raises $T_C$ well above $T_r$.
When these higher energy photons strike the disk, they
deposit energy via Compton recoil, raising the gas temperature.

In addition to comparing the post-processed temperatures to the \texttt{AthenaK} temperatures, we can also compare the temperatures between the quadrupolar simulation snapshot (upper row) and the dipolar simulation snapshot (lower row). The dipolar simulation snapshots all have small coronal patches with extremely high temperatures.  We ascribe their existence to high magnetic dissipation rates because cooling is thoroughly dominated by inverse Compton scattering, and the radiation intensity has a much smoother distribution. In comparison to lower accretion rate simulations \citep{Nagele+2026a}, all these near-Eddington coronae have generally lower temperatures (except for the hot patches in the dipolar simulations).

Fig. \ref{fig:Xir} shows the ionization parameter at the photosphere:
\begin{align}
    \xi \equiv \frac{4 \pi \int_{7.1 \;\rm keV}^\infty F_\nu d\nu}{n_{\rm photosphere}},
\end{align}
where $F_\nu$ is the flux incident on the photosphere, for one snapshot from each simulation. These vary only slightly between the different simulations.  In all four, $\xi \propto r^{-2}$, and in all four the smallest value (at $r \approx 20 - 60 r_g$, corresponding to the inflow equilibrium radius for each simulation) is $\sim 10^4 - 10^5$.
These ionization parameters are extremely high---$\xi> 3000$ typically means the medium is fully ionized.  However, this result is in line with the increasing $\xi$ as a function of $\mdot$ seen in \citet{Nagele+2026b}. Such a large ionization parameter means that we should expect no atomic features in either the local or observed spectra. We note that atomic features may be produced 
deeper inside the disk than we consider here, 
but they will be extremely broadened 
after burrowing out of scattering optical depths in the thousands to millions. Atomic features may also be produced at larger radii than where these simulations achieve inflow equilibrium ($r_{\rm inflow} \in [21,60] \;r_g$).

\begin{figure*}
\centering
\includegraphics[width=0.9\linewidth]{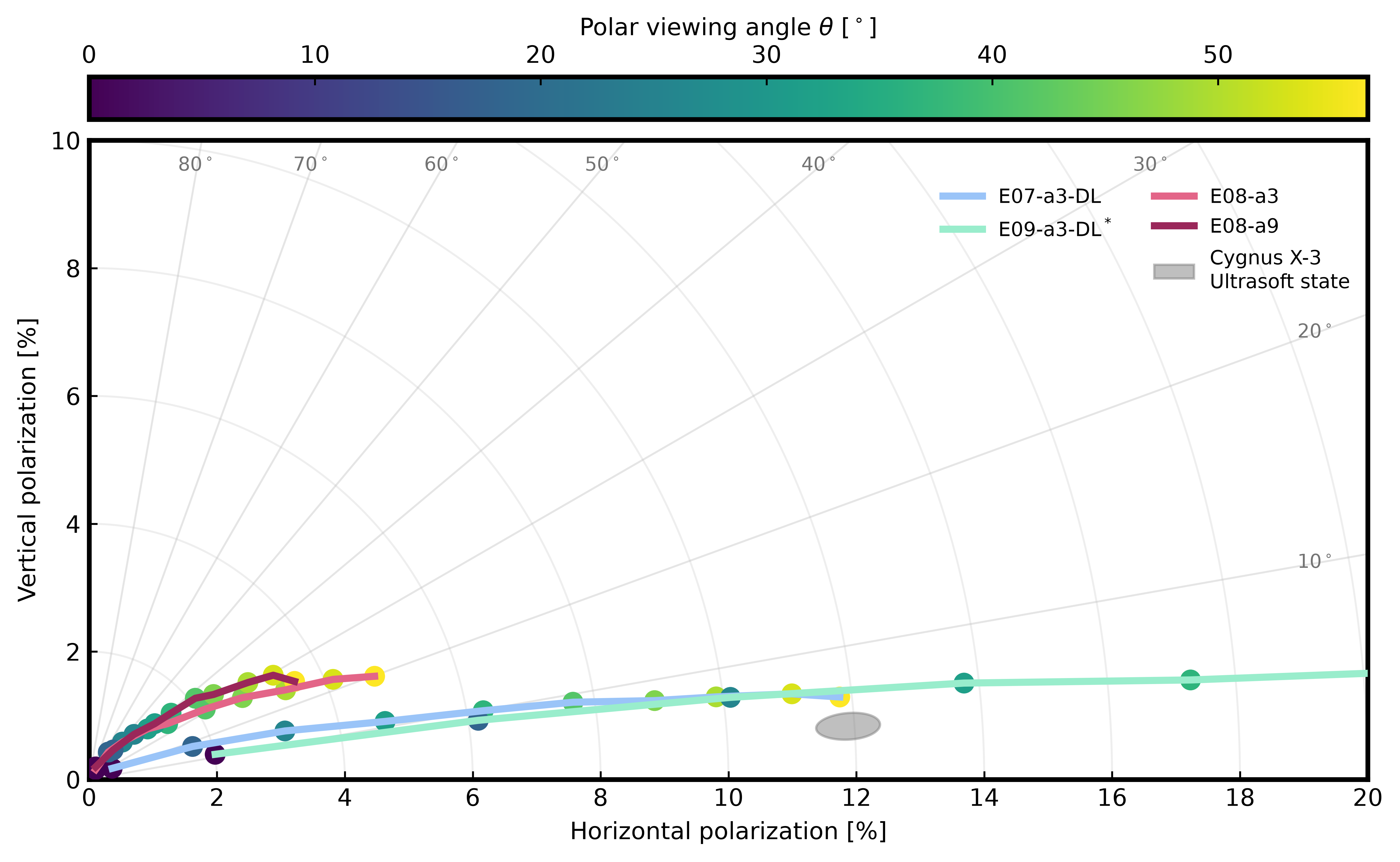}
    \caption{Polarization components for each simulation (colored lines) viewed at different polar viewing angles (colored dots). The polar grid shows $PD$ versus $PA$. The gray oval is the IXPE observation of Cygnus X-3 in the ultrasoft state.   }
    \label{fig:pol_cygx3}
\end{figure*}

\subsection{Spectra} \label{sec:results_obsspec}

\subsubsection{Overview}

Fig.~\ref{fig:nuLnu_polar} shows examples of the spectra seen by a distant observer for several different polar viewing angles (different colors) for a single snapshot from two of the simulations, the E08-a3 simulation (left panel) and the E09-a3-DL$^*$ simulation (right panel). We show only two of the four because magnetic field topology turns out to be the most important factor in determining the final spectrum.
The shapes of the observed spectra, for all simulations and viewing angles, are dominated by a quasi-thermal component to the spectrum, where we define a quasi-thermal spectrum as having a rising power law at energies below the peak (in $\nu L_\nu$ space), rollover at energies near the peak and progressively steepening curvature at energies above the peak.
In all snapshots from quadrupolar simulation, the entire spectrum is well described as being quasi-thermal. 

This is in contrast to the dipolar simulations, which have an additional soft power-law tail starting at $E\sim30$ keV. This tail is present for observers at all inclinations. 
This soft power law is likely due to small sectors of the corona which have extremely high heating rates. These sectors are present in the dipolar simulations, but not in the quadrupolar simulations, indicating that they originate from a heating process 
dependent on field orientation. We note that the dipolar simulations generally produce stronger outflows in the polar regions (the jet and the jet sheath, in which there is a wind, \citealt{Zhang2025ApJ...995...26Z}), which can transport turbulent magnetic fields into the corona more efficiently.

Fig. \ref{fig:spectra} shows the observed spectra from all snapshots (5 snapshots x 2 hemispheres = 10 lines for each simulation) for two different polar viewing angles, face on and $\theta=60^\circ$, the former chosen because their luminosities correspond to the low end of the ULX range, while the latter chosen because their luminosities correspond to the high range of the thermal state of X-ray binaries. 
At both inclinations, the distinction between the two magnetic field geometries is clear for energies above $\sim30$ keV. Besides the offset of the luminosity, the main difference between the two panels is that the peak of the spectrum shifts to lower energies for the $\theta=60^\circ$ viewing angle. 

\subsubsection{Luminosity dependence 
on observer inclination}

The first panel of Fig. \ref{fig:properties} shows the observed luminosity as a function of observer inclination. 
Throughout this paper we define ``observed luminosity" as the apparent isotropic luminosity, i.e., $L_{\rm app} = 4 \pi \,   dL /d\Omega$ for $L$ measured in the frame of a distant observer.
The figure shows that the observed luminosity decreases sharply with more highly inclined viewing angles.
Face-on views have higher apparent luminosities than the isotropic luminosity of the system, by a factor of 2.5-3.2.  This ``beaming" is entirely due to the shape of the disk.

Although \texttt{AthenaK} does not predict spectra, it does predict the viewing angle-dependence of the observed luminosity. 
In this regard, our results and those of \texttt{AthenaK} are in good agreement.
Both methods find that
$d\log L/d\cos\theta$ is roughly constant from $\theta = 0^\circ$ to $\theta = 60^\circ$: 
in our case the slope is $d\log L/d\cos\theta\simeq 1.8$ and in \texttt{AthenaK} it is $d\log L/d\cos\theta\simeq 1.6$ (Fig.~22 of \citealt{Zhang2026arXiv260305588Z}).
The only contrast is the slight downward curvature at $\theta>30^\circ$ predicted by
\texttt{Pandurata}, which is not evident in the \texttt{AthenaK} transfer solution.
The shallower slope for small polar angles in our calculation 
is due to a difference in the way cells near the polar axis are treated.
In \texttt{Pandurata}, we do not include any cells that have densities within a factor of 10 of the density floor, a policy that suppresses emission from cells near the axis.
In contrast, the luminosity from 
these cells is included in \texttt{AthenaK}.
In addition, the density reduction approach to estimating the source term at the density floor (Appendices A, B of \citealt{Zhang2026ApJ..1001..138Z}, see also the middle column of Fig.~6 of \citealt{Zhang2025ApJ...995...26Z}) enhances the luminosity near the axis further.

\subsubsection{Additional spectral/inclination characteristics}

The subsequent panels of Fig. \ref{fig:properties} describe other aspects of the observed spectra. The second panel shows the energy of the peak in $\nu L_\nu$. 
This energy decreases with increasing polar angle. For geometrically thin disks, the primary effect of changing inclination angle is special relativistic boosting, as the beamed emission from the approaching side of the disk outshines the receding side, which pushes the location of the
spectral peak to higher energies. In the disks with geometrically thick envelopes considered here, the envelope blocks emission that would otherwise be heavily boosted. The primary variation with viewing angle is thus geometrical. Observers at 
more edge-on viewing angles tend to see more of the cooler outer disk than face-on observers, who preferentially see the hotter inner disk.
In respect to this property, the dipolar and quadrupolar simulations are similar, although the photon energy of the spectral peak in the quadrupolar cases is, on average, $\sim 0.5$~keV lower than in the dipolar simulations.

The third panel describes the slope of the continuum at high energies; this is very different in the two cases.
It is moderately soft for the dipolar simulations ($2<\Gamma<3$) and 
extremely soft
for the quadrupolar simulations ($4<\Gamma<7$). In both cases, there is 
little dependence on viewing angle. 
This is as expected, with the power-law flux coming from inverse-Compton scattering in the corona, well above the disk, thus minimizing geometric effects (a spherical cloud looks the same from all angles).

Finally, the fourth panel shows the breadth 
of the observed spectrum, quantified by the FWHM measured in log space. Our spectra have widths in the range 0.8-1.05 dex.
Not surprisingly, given that they comprise a wide range of disk surface temperatures, they are
broader than a single blackbody spectrum (FWHM$\approx0.55$ dex). However, it is somewhat
surprising that most of our spectra are broader than classical disk models (\texttt{kerrbb} has a typical FWHM$\approx0.81$ dex) as well as disk spectra predicted by atmosphere calculations (such as \texttt{BHSPEC} \citep{Davis2005ApJ...621..372D}).
This extra broadening is due mostly to Compton broadening in the warm accretion disk atmosphere below the photosphere.

\begin{figure}
\includegraphics[width=\linewidth]{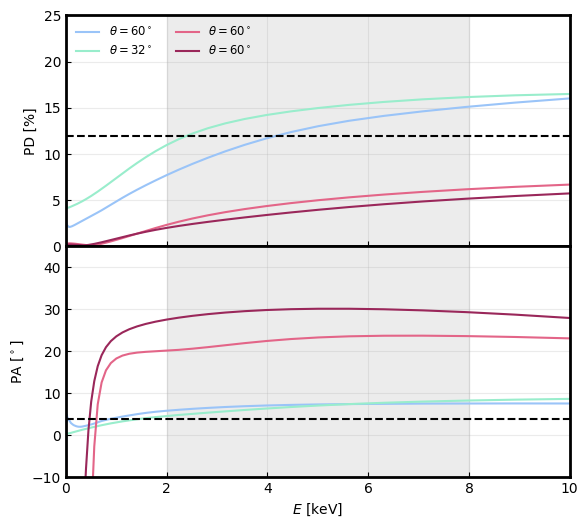}
    \caption{Energy dependent $PD$ and $PA$ for selected inclinations (colors are consistent with previous figures, e.g. Fig. \ref{fig:pol_cygx3}) near the IXPE band (indicated by the shaded region). The dashed horizontal lines indicate the energy averaged observations of Cygnus X-3 \citep{Veledina2024A&A...688L..27V}. We do not show the spectral polarization at higher energies because the polarization degree above $E=30$ keV is not converged for the photon packet number we use in this paper.  
    }
    \label{fig:pol_energy}
\end{figure}

\subsection{Polarization} \label{sec:results_obsspec}

Fig. \ref{fig:pol_cygx3} shows the polarization degree versus polarization angle for each viewing angle in the northern hemisphere (indicated by the color of the dots) for each simulation (indicated by the color of the lines). As in previous work \citep{Schnittman2009ApJ...701.1175S,Schnittman2010ApJ...712..908S,Schnittman_2013b}, we define the 
the polarization angle so that $PA = 90^\circ$ corresponds to an electric field parallel to the disk's rotation axis (see also Sec.~\ref{sec:methods_post}).
We average the polarized spectra over time and azimuthal angle, to mimic the properties of an IXPE observation.  
It is noteworthy that the PD and PA measured in the ultrasoft state of Cyg~X-3 \cite{Veledina2024A&A...688L..27V} lie very close to the tracks from both quadrupolar simulations, with inclination $\simeq 30^\circ$ for the E09-a3-DL$^*$ simulation and $\simeq 60^\circ$ for the E07-a3-DL simulation.
 
Fig. \ref{fig:pol_energy} shows the energy dependence of $PD$ and $PA$ for each of the simulations at a single inclination, selected so that the energy averaged $PD$ would be as close as possible to the observed value of $11.9\%$ in Cygnus X-3 \citep{Veledina2024A&A...688L..27V}. 
The gray box shows the IXPE band. In all four simulations, the $PD$ increases with photon energy while the $PA$ is almost independent of it.
Both dipolar simulations are far from the Cyg~X-3 PD and PA for all observed energies.

\begin{figure}
\includegraphics[width=\linewidth]{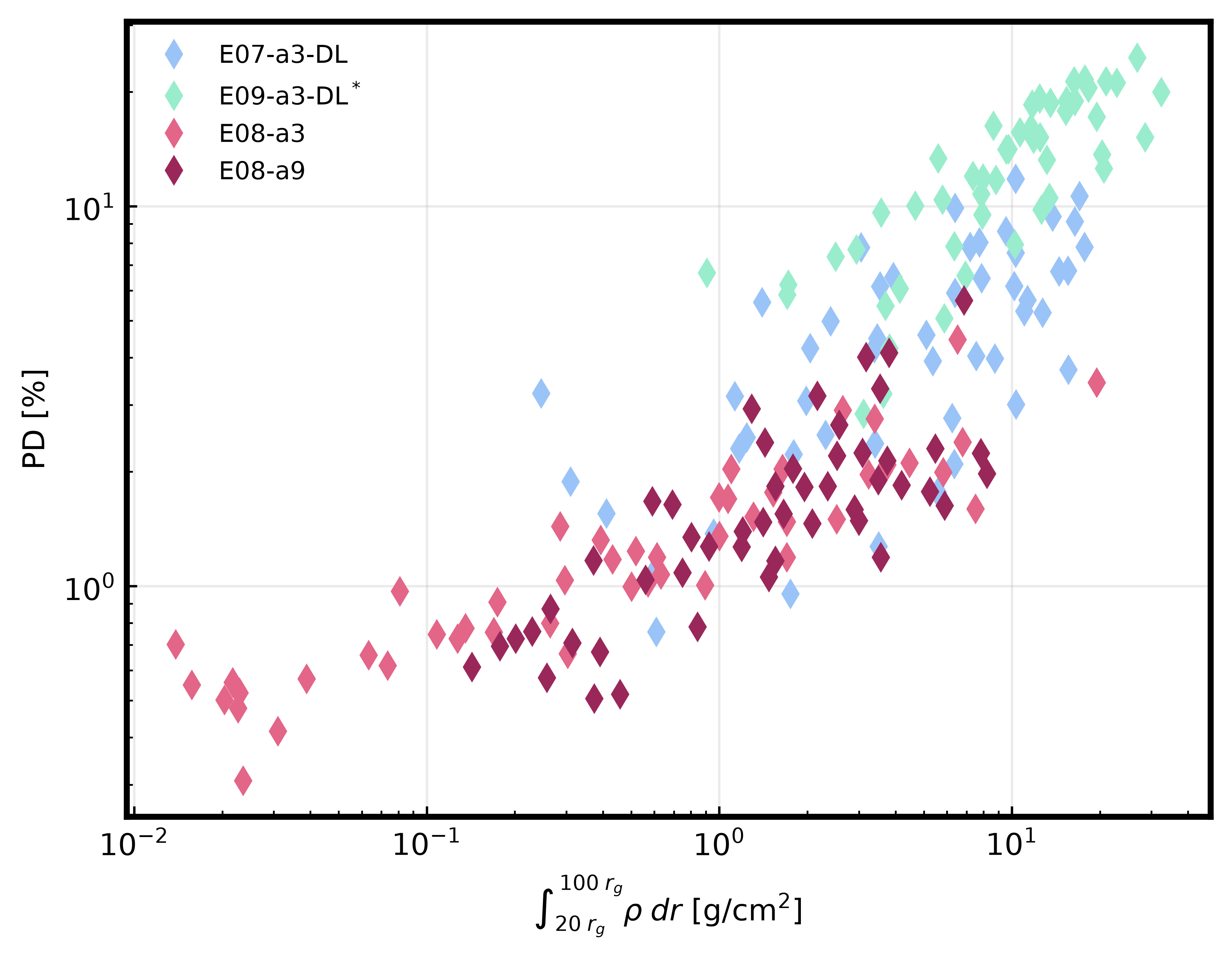}
    \caption{Polarization degree versus column density outside $r=20\;r_g$ for each polar viewing angle. $|\theta-180^\circ|=0^\circ$ (face-on viewing angles, which look through regions at the density floor) and $|\theta-180^\circ|>60^\circ$ (edge-on viewing angles, which are occluded by the disk) are not shown. }
    \label{fig:pol_sigma}
\end{figure}

The 
strong
polarization of the quadrupolar simulations has two origins: the overall density in the corona and the geometry of the corona. In the quadrupolar simulations, there are more electrons between the accretion disk and the observer than in the dipolar simulations (Fig.~\ref{fig:Tcomp}). The observer therefore sees a higher proportion of photons which have scattered at least once. For accretion disks with geometrically thick envelopes resulting in funnel-like coronal geometries, coronal scatterings tend to increase the polarization degree (cf. Appendix A). To make this argument quantitative, Fig.~\ref{fig:pol_sigma} shows the average column density in the radial direction outside $r=20\;r_g$ for $15^\circ<\theta<60^\circ$ versus the polarization degree seen by observers at that inclination. There is a strong correlation between Thomson optical depth and polarization degree. 

Although this correlation is largely independent of the magnetic topology, there is a weak tendency toward higher polarization degree for quadrupolar fields than dipolar, even at the same optical depth. This brings up the second factor, the specific geometry of the corona. Fig. \ref{fig:Tcomp} shows that the E09-a3-DL$^*$ simulation had a narrower photospheric opening angle than E08-a3, and this difference in opening angle is generic to these magnetic field geometries (although slightly exaggerated by these two particular snapshots; see Fig. 4 of \citealt{Zhang2026arXiv260305588Z} for time-averaged photospheres). We believe this difference in opening angle explains the slight offset between the dipolar simulations and quadrupolar simulations in Fig. \ref{fig:pol_sigma}. Note that reflections off of the photosphere can also alter the polarization properties of a photon packet and it is plausible that reflections are playing a role in the offset between the two geometries (cf. Appendix A).

\section{Discussion} \label{sec:discussion}

In this paper, we consider several simulations with identical black hole masses, nearly the same accretion rate (roughly Eddington), but different black hole spins and magnetic topologies. In all four of them, magnetic pressure dominates in the majority of the volume.  However, in three of them (E08-a3, E08-a9, and E07-a3-DL), most of the gas mass is confined near the midplane, and the gas pressure gradient supports the midplane matter against vertical gravity.  In the exception, E09-a3-DL, magnetic pressure dominates everywhere, creating a magnetically elevated thick disk \citep{Zhang2025ApJ...995...26Z}.

Most importantly for the observable properties of the disks in all four simulations, the magnetically-supported envelope puffs up enough matter to make the photosphere conical, restricting the corona to the open portion of the cone.  Any observable imprint of cone opening-angle can therefore become a diagnostic of magnetic field topology because
the cases with a quadrupolar magnetic field have narrower cones than the ones with a dipolar field\footnote{Note that although E09-a3-DL$^*$ has developed a current sheet in the midplane like the dipolar simulations, the density distribution in the envelope and corona is much more similar to E07-a3-DL than to the dipolar simulations. If the simulation were run longer, it is possible that the envelope would eventually evolve to be more similar to the envelopes in the dipolar simulations, but in the snapshots considered in this paper that is not yet the case and we will group the quadrupolar simulations together.}.

However, the link between magnetic structure and cone geometry is supplemented by a link between accretion rate and cone geometry.   Systems with higher accretion rates have narrower funnels, whereas systems with lower accretion rates have geometrically thinner envelopes. 
At accretion rates low enough that the cone effectively disappears and a much smaller fraction of directions is blocked by the optically thick disk, the spectra and polarizations might be qualitatively different \citep{Nagele+2026a}.
For these reasons,
we stress that our results are applicable only to near-Eddington accretion cases. Furthermore, the diagnostics of magnetic field geometry which we discuss in Sec. \ref{sec:discussion_magnetic} are most relevant to systems with comparable intrinsic accretion rates. In this study, we consider four simulations which span $\mdot\in[.73,.91]$. Our results are dramatic enough that they need not be limited to this range, but they should not be extrapolated too far outside of it.

\subsection{Viewing angle/luminosity degeneracy}
\label{sec:discussion_viewing}

In the previous paragraph, we spoke about trends with accretion rate.  The most common way to estimate accretion rate is through the observed luminosity.  However,
we can observe any particular system along only a single 
line of sight. This fact makes the measured luminosity only a rough indicator of the true luminosity because $dL/d\Omega$ 
depends strongly on 
inclination
angle 
(Fig. \ref{fig:spectra}),
dropping by a factor of 5-10 between $\theta=0^\circ$ and $\theta=60^\circ$ (Fig. \ref{fig:properties}). 
Conventional thin disks, e.g., as modeled by \texttt{kerrbb}, 
have a much weaker inclination dependence: for this range of angles, $dL/d\Omega$ falls by only a factor of 1.7 for $a=0.3$ and 1.1 for $a=0.9375$. 
The difference between the polar viewing angle dependence in our spectra as compared with \texttt{kerrbb} is due to obscuration by the accretion disk. It is much harder for photons to reach observers at inclined viewing angles because in many cases the geometrically thick disk atmosphere (Fig. \ref{fig:Tcomp}) attenuates photons traveling towards inclined observers. Thus \texttt{Pandurata} is the ideal tool to use in post-processing analysis; its Monte-Carlo formalism is well-suited for arbitrary geometries and complicated photon scattering histories.

Such strong viewing-angle dependence has significant consequences.  For example, in any particular XRB, its true luminosity could be as much as an order of magnitude different from its observed value.  To place it correctly in a spectral hardness/luminosity diagram \citep{Fender2004}, one would need to know both its inclination angle and the specific shape of the radiation pattern for the accretion rate, magnetic topology, and black hole spin of the object. Consequently, the range of luminosities exhibited in such a diagram containing a large sample of objects (e.g. as in \citealt{Dunn+2010}) could be considerably wider than the range in their angle-integrated luminosities.

\subsection{Polarization of highly-ionized optically thick atmospheres}

With the launch of IXPE, the polarizations of many X-sources have finally been measured, creating a potentially powerful new diagnostic of the structure and radiative dynamics of X-ray sources.  Making use of this new information requires model calculations of how polarization relates to system properties, and the computational astrophysics community has responded by calculating this relationship for a number of specified geometries \citep{Groger2026ApJ..1008L..37G,Krawczynski2026ApJ...998L..47K} and, via post-processing, GRMHD simulations \citep{Fragile2025ApJ...991...80F,Fragile2026arXiv260908895F}.
Our method is a significant improvement in physical detail from any of the previous work. The simulations we post-process employ genuine radiation transfer to calculate cooling rates, we impose self-consistency on the coupled disk-corona system, and we account for non-Planckian seed photon spectra. 
The polarization fraction of our spectra has a wide range ($1-25\%$), but is usually higher than pre-IXPE estimates, which were based on simplified geometries.

Because the polarization direction for views along the system axis must be in the horizontal plane, and the system is near-axisymmetric, the polarization fraction for near-polar views is always small.  As the observer's view swings from polar toward equatorial, the intrinsic constraint on the polarization direction weakens, but the direction nonetheless
skews closer to horizontal as the viewing angle increases. This happens because inclined observers 
preferentially receive
photons 
scattered in the upper portions of the corona,
which can be reached only by photons traveling upward; dipole scattering gives these photons 
nearly-horizontal polarization directions.

In this way, the polarization direction can serve as a diagnostic of the disk's inclination angle with respect to the observer's line of sight (Fig.~\ref{fig:pol_cygx3}).  However, as that figure also shows, the calibration of inclination angle with respect to polarization angle also depends on other parameters of the system.  Polarization angle is then a constraint on--- but not a direct indicator of--- the disk's inclination.

\subsection{Spectrum and polarization do not show obvious spin dependence}
\label{sec:discussion_spin}

Two of the simulations that we post-processed in this paper had different spins, E08-a3 with $a=0.3$ and E08-a9 with $a=0.9375$. Both the spectral and polarization signals from these two simulations are not readily distinguishable from each other. Previous work has predicted that a simulation's black hole spin will have a large effect on the spectral \citep{Kinch_2021} and polarization \citep{Schnittman2009ApJ...701.1175S,Schnittman2010ApJ...712..908S} signatures from black holes accreting at sub-Eddington rates. For these near-Eddington simulations, however, much of the observed signal originates at relatively large radii, ($r\sim 15-30\;r_g$, cf. Appendix A) and consequently the black hole spin, which effects primarily the $r<10\;r_g$ region, does not have a large impact on either spectrum or polarization.

\subsection{Spectrum and polarization as diagnostics of magnetic topology}
\label{sec:discussion_magnetic}

The magnetic topologies have distinguishable observational features in both their spectral hard X-ray components and their polarization. Spectrally, as we show in Fig.~\ref{fig:spectra}, the simulations with dipolar magnetic fields have a soft power-law component which sets in at $E=20-30$ keV, whereas this component is absent from the quadrupolar magnetic field simulations.  In terms of polarization, the dipolar simulations have much smaller polarization fractions 
than the quadrupolar simulations. Both of these features have the potential to discriminate between magnetic topologies in observed systems, providing the system's accretion rate is known and is in the near-Eddington regime.

It is somewhat surprising that magnetic field configuration plays such a large role in determining polarization degree. The region of the simulation that determines the polarization degree is the region near the surface of last scattering, located outside the scattering photosphere. We have shown that the two magnetic geometries produce different densities in the corona (Fig. \ref{fig:pol_sigma}), but we do not yet have an explanation for this.

\subsection{Dipolar magnetic topology associated with\\ the XRB soft state spectrum}

The XRB soft state is defined empirically by three conditions: a) $L<10^{39}$ erg/s; b) most of the luminosity is in a quasi-thermal component; and c) a soft power law is present starting at 10-30 keV. If condition a) is violated, the source is categorized as an ULX, which comes with its own spectral state classification \citep{Sutton2013MNRAS.435.1758S,Kaaret2017ARA&A..55..303K}. If condition b) is violated, the spectrum is dominated by a power law and is either in the hard state or the steep power-law state. If condition c) is violated, then either the observation does not have sufficient depth to find the power law, or the source is said to be in an ultrasoft state. Cygnus X-3 is the best studied source with an ultrasoft state, and we will discuss this source further in Sec. \ref{sec:discussion_cygX3}.

The predicted spectra from the dipolar simulations from an inclined viewing angle (Fig. \ref{fig:spectra}, 2nd panel) satisfy all three of these conditions, making these simulations \textit{excellent candidates to 
produce the XRB soft state}. In contrast, face-on views yield an apparent luminosity so large they would be considered ULXs, even though the total luminosity of these systems is $< 10^{39}$~erg~s$^{-1}$ (a weaker version of the geometric beaming effect discussed in \citealt{King2009}).
Systems otherwise alike but having quadrupolar magnetic field do not have a power law component and violate condition c).

\begin{figure}
\includegraphics[width=\linewidth]{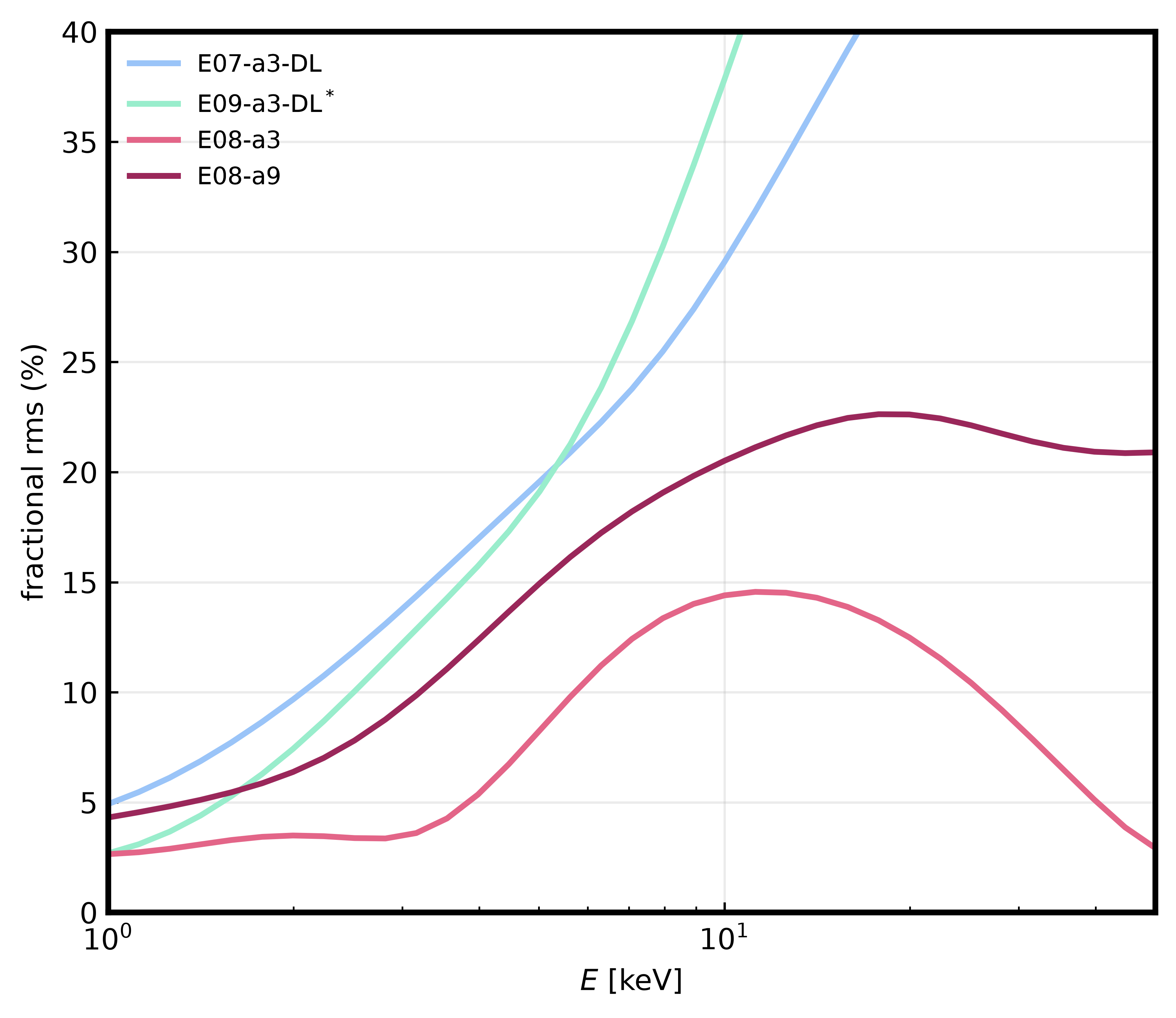}
    \caption{Fractional rms for the five snapshots in each simulation, computed using the angle averaged spectra. }
    \label{fig:rms}
\end{figure}

There is another argument that favors associating dipolar geometries with 
the XRB soft state. The soft state is observed to have very low variability \citep{Churazov2001MNRAS.321..759C}, and \citet{Zhang2025ApJ...995...26Z} showed that the dipolar simulations had significantly lower variability than the quadrupolar simulations \citep[Fig. 10 of][]{Zhang2025ApJ...995...26Z}. 
We investigate the spectral dependence of the variability in Fig. \ref{fig:rms}, analogous to Fig. 2 of \citet{Gierlinski2005MNRAS.363.1349G}. The observed fractional rms increases from the few percent level at 1~keV to tens of percent at 10~keV, very similar to what we find in all four of the Near-Eddington simulations (note that only 5 snapshots go into each rms curve and these calculations are only meant to show order of magnitude agreement).

In this paper, we have also made polarimetric predictions, and a comparison of the predicted polarization from the dipolar simulations (Fig. \ref{fig:pol_cygx3}) to IXPE measurements of an XRB in the soft state with a known jet axis would be useful in testing our calculations. Unfortunately, the only IXPE measurements which satisfy those criteria are of Cygnus X-1, which has a low Eddington ratio of $\mdot \in [0.01,0.1]$ \citep{Zdziarski2002ApJ...578..357Z,Miller-Jones+2021} and is therefore not comparable to the simulations in this paper.

\subsection{Quadrupolar magnetic topology in Cygnus X-3}
\label{sec:discussion_cygX3}

Cygnus X-3 is a galactic X-ray binary frequently observed in the radio (it is sometimes referred to as a micro-quasar). It is wind-fed, like Cygnus X-1, but has a close Wolf-Rayet companion, with a binary orbital period of just 4.8 hours \citep{Veledina2024NatAs...8.1031V}, whereas Cygnus X-1 has a wider orbit.
Because the Wolf-Rayet companion is so near, Cygnus X-3 is heavily obscured, increasing the difficulty of studying its spectrum. Recent IXPE observations of high polarization degree with a $PA$ perpendicular to the assumed disk axis imply that there is a funnel-like geometry
present (because photons have to travel vertically before scattering toward the observer) and this further implies that we are viewing the source from a disfavored angle, which would mean that the intrinsic luminosity of Cygnus X-3 is in the ULX regime \citep{Veledina2024NatAs...8.1031V}. This prompted the authors of that study to refer to it as a hidden ULX, although its spectral states have historically been discussed in terms of the XRB spectral states rather than ULX spectral states \citep{Szostek2008MNRAS.388.1001S}.

For these reasons,
there are no reliable estimates for the accretion rate of Cygnus X-3, but for the rest of this subsection we will compare our calculations to observations of Cygnus X-3 under the assumption that it is a near-Eddington accretor. 
Cygnus X-3 undergoes spectral state transitions, with a hard state, a soft state, and an ultrasoft state. The soft state is characterized by a quasi-thermal component peaking in the $5-7$ keV range and a soft power law component at higher energies (20-30 keV and above). This is qualitatively similar to the spectra we predict for the dipolar simulations, the only difference being the location of the quasi-thermal component, which is at higher energies in the observations than in Fig. \ref{fig:spectra}. This offset may be at least in part an artifact of the large absorption in the 1-3~keV band \citep{Szostek2008MNRAS.388.1001S} or a consequence of a black hole mass less than $10\,\msun$.
The ultrasoft state is characterized by a similar quasi-thermal component, but without a power-law at higher energies. The spectra in Fig. 8 of \citet{Szostek2008MNRAS.388.1001S} extend two orders of magnitude below the peak flux in $\nu F_\nu$ space without any hint of a power law, and this is consistent with the spectra we predict for the quadrupolar simulations. 
Interestingly, the transition from ultrasoft to soft states is usually accompanied by a radio flare. The quadrupolar simulations have much weaker jets than the dipolar simulations, and if this radio flare originates from a jet, then that would be two pieces of evidence pointing towards a change in the magnetic field geometry as the origin of the state transition in this source. 
We note that in none of our simulation snapshots do we find any spectra resembling the hard state of Cygnus X-3.

\citet{Veledina2024A&A...688L..27V} presented IXPE observations of Cygnus X-3 while it was in the ultrasoft state, finding an extremely high polarization degree ($12\%$) and that the $PA$ was perpendicular to the assumed symmetry axis of the system. These observations are shown in gray in Fig. \ref{fig:pol_cygx3} and with the horizontal dashed lines in Fig. \ref{fig:pol_energy}. The energy averaged $PD$ and $PA$ are extremely close to our predictions for the quadrupolar geometries. The only difference between our predictions and the observations is the energy dependence of the PD, which increases with energy in our predictions, but is relatively constant in the observations. The similarities of both the spectra and the polarization to the predictions from the quadrupolar simulations suggest that during the course of these observations, Cygnus~X-3 may have had a quadrupolar magnetic geometry.

No broad Fe~K$\alpha$ line is detected in the \citet{Veledina2024A&A...688L..27V} observations of the ultrasoft state, although a broad Fe~K$\alpha$ line is sometimes present in the soft and ultrasoft states of Cygnus X-3 \citep[Fig. 8 of][]{Szostek2008MNRAS.388.1001S}. The fact that we do not see a line in any of our predicted spectra is not in conflict with those observations, as we have not extended our \texttt{PTransX} calculations beyond the radius of inflow equilibrium.  We expect that this outer region of the disk will be less highly ionized and therefore capable of creating Fe~K$\alpha$ photons (Fig. \ref{fig:Xir}); in such an optically thick accretion flow, the emission line will be subject to Compton broadening.

\begin{figure*}
\includegraphics[width=\linewidth]{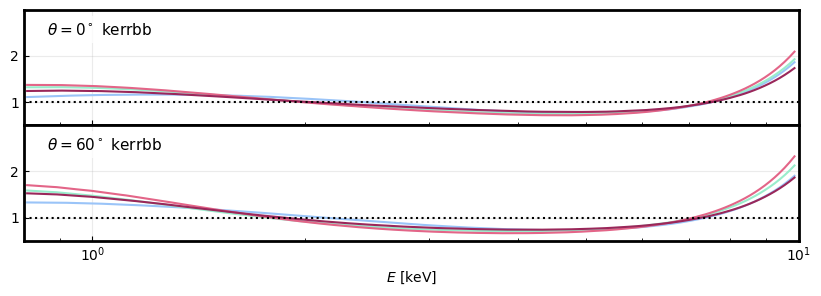}
    \caption{Ratio of predicted spectra to fitted \texttt{kerrbb}, at two different polar viewing angles. Inclination and mass are set to their true values while spin and accretion rate are allowed to vary.  }
    \label{fig:fit_kerrbb}
\end{figure*}

\subsection{A continuum between XRB and ULX spectra?}
\label{sec:discussion_XRB_ULX}

ULXs have their own spectral classification scheme \citep{Kaaret2017ARA&A..55..303K}, and one of these classes, \textit{broadened disk} ULXs, is qualitatively similar to the spectra we have presented. Indeed, \citet{Sutton2017ApJ...836...48S} pointed out that broadened disk ULXs appear to be very similar to soft state XRBs, when sufficient low energy coverage can be obtained, because the spectra of both classes can then be seen to have peaks considerably wider than standard disk models, such as \texttt{kerrbb}
\citep{Li2005ApJS..157..335L}. When a \texttt{kerrbb} model is fit to these observations, the model prediction is too low
at both high energies ($E>5$ keV) and low ($E<1$ keV) \citet{Sutton2017ApJ...836...48S}. 

Although we cannot rigorously fit our predicted spectra to the observed data because we are limited by the small parameter space spanned by the simulations, 
we can perform a test analogous to Fig.~4 of \citet{Sutton2017ApJ...836...48S} in which we treat our predicted spectra as observations. 
To do this, we use the pythonic version of \texttt{XSPEC} \citep{Arnaud1996ASPC..101...17A}. We set inclination and black hole mass to their true values and allowed the accretion rate and spin to vary freely.
We then minimized the ratio of the data to the model using \texttt{scipy.optimize.least}$\_$\texttt{squares} with the Trust Region Reflective algorithm and the three point method for computing the Jacobian. We tried several different methods of fitting, but the results were insensitive to the different methods. 
Figure~\ref{fig:fit_kerrbb} shows the results  
for two different polar viewing angles. We limit this fit to $0.8<E<10$ keV because we do not have simulation data 
outside $r=100\;r_g$, which means our spectra are missing flux below about $E \approx 0.8$ keV. Despite the difference in energy ranges, the same trend as in \citet{Sutton2017ApJ...836...48S} can be seen. The predicted spectra lie above the \texttt{kerrbb} models at high energies and at low energies.

The similarity of our fit residuals to those of the observations \citep{Sutton2017ApJ...836...48S} is very encouraging. It also adds credence to their proposal that high luminosity XRB soft states have accretion flows similar to those of broadened disk ULXs at the low end of their luminosity range.
Because, as we have shown, the observed luminosity of a near-Eddington accretion flow can change by an order of magnitude due merely to a tilt in its orientation to the line-of-sight, these two classes could be mingled over the span of luminosity $\sim 3 \times 10^{38} - 3 \times 10^{39}$~erg~s$^{-1}$.
More classificational blurring could be due to
order unity variations in $\mdot$ because they
do not drastically change the nature of the accretion flow when $\mdot \approx 1$ \citealt{Zhang2025ApJ...995...26Z}).
Unlike the XRB soft state, the ULX observations are consistent with both quadrupolar and dipolar geometries, because they lack high energy spectral coverage. If spectra extending out to $\sim50$ keV could be obtained for these sources, the presence or absence of a power-law at these energies could be used to discriminate between the two scenarios, although the extragalactic nature of ULXs would make such observations resource intensive.

\subsection{
Disk geometry and the \\ X-ray weakness of LRDs}
\label{sec:discussion_LRDs}

LRDs are a class of high-redshift galaxies with several distinctive observational characteristics.
They are luminous and compact \citep{Labbe2023Natur.616..266L,Matthee2024ApJ...963..129M,Greene2024ApJ...964...39G}, leading to the suggestion that they might be powered in part by near/super-Eddington accretion onto a SMBH \citep{Maiolino2024A&A...691A.145M,Kocevski2023ApJ...954L...4K,Naidu2026Natur.656..329N}. However, they have an optical SED that has not yet been unambiguously explained \citep{Akins2025ApJ...991...37A,Inayoshi2025ApJ...980L..27I,Liu2025ApJ...994..113L,Liu2026ApJ..1010...88L,Liu2026arXiv261028720L,Kaaz2026arXiv260920920K,Naidu2026Natur.656..329N}, few radio detections \citep{Gloudemans2025ApJ...986..130G}, and few X-ray detections \citep{Yue2024ApJ...974L..26Y,Maiolino2025MNRAS.538.1921M,Sacchi2025ApJ...989L..30S,Chen2026arXiv261032430C}. The simulations we postprocessed in this paper have been previously discussed in the context of LRDs. \citet{Zhang2025ApJ...995...26Z} proposed that the Balmer break typically observed in LRDs could originate in cold winds which fall back onto the accretion disk at large radii \citep[see also][]{Kaaz2026arXiv260920920K}. These winds would in some cases actually form the photosphere of the disk, thus explaining the Balmer break.

The X-ray weakness is a particularly puzzling characteristic of LRDs, because X-rays are observed for nearly all known BH accretors. 
Previous explanations for how near/super-Eddington accreting black holes might be seen as X-ray weak
invoked angular dependence, 
arguing
that X-rays should be observed only from a face-on view
\citep{Pacucci2024ApJ...976...96P,Madau2024ApJ...976L..24M,Trinca2026A&A...710A.289T,Kritos2026ApJ..1004..226K}. However, no such examples of high redshift LRDs with X-ray emission have come to light, despite exhaustive searches \citep{Sacchi2025ApJ...989L..30S}.

Here, we propose a different solution: that near-Eddington accretion is intrinsically X-ray weak \textit{from all viewing angles}, including the poles. 
As already mentioned in Sec.~\ref{sec:results_therm}, the coronal temperatures in the near-Eddington simulations ($\sim 10^7 - 10^8$~K) are systematically lower than in lower accretion rate simulations ($\sim 3 \times 10^8 - 10^9$~K: \citealt{Nagele+2026a}).  This fact alone would give them weaker hard X-ray emission.  The contrast in temperature can be explained as a consequence of a contrast in geometry.
In the funnel-like geometries present in all four near-Eddington simulations, the ratio of soft photon 
intensity to soft photon flux
will always be higher than in lower accretion rate systems with more disk-like geometries because photons scatter many more times before escaping the system.  If the coronal dissipation rate per electron scales with the soft photon flux, higher soft photon intensities lead directly to lower temperatures.

All four of the simulations fall below the current upper limits for detecting X-rays in LRDs \citep{Sacchi2025ApJ...989L..30S}, but if future observations push the upper limits to lower luminosities, it may be possible to discriminate between the two magnetic geometries. Note that at higher black hole masses, the peak of the spectrum shifts to lower energies, so that there would be fewer photons in the observable range.

\citet{Zhang2025ApJ...995...26Z} caution that although the highly ionized nature of the inner flow of Near and Super-Eddington accretors makes the radiation GRMHD simulations scale free in the hot regions of the flow, opacity effects will matter in the colder regions; 
extrapolation from $10 \;\msun$ simulations to the much higher black hole masses expected to be associated with LRDs may pose complications for the above arguments.

\subsection{Comparison to previous work}
\label{sec:discussion_previous_work}

There have been a number of previous spectral post-processing calculations of near-Eddington and super-Eddington accretion \citep{Kitaki2017PASJ...69...92K,Narayan2017MNRAS.469.2997N,Wielgus2022MNRAS.514..780W,Mills2024ApJ...974..166M}, although to our knowledge there have not yet been any polarization predictions. None of these previous works included atomic opacities, and only \citet{Mills2024ApJ...974..166M} solved for thermal balance and used a relativistic Monte Carlo code for Compton scattering, as we do. We cannot compare directly to the results of \citet{Kitaki2017PASJ...69...92K,Narayan2017MNRAS.469.2997N,Mills2024ApJ...974..166M}, all of which investigated super-Eddington accretion. We can however, compare directly to the spectra of \citet{Wielgus2022MNRAS.514..780W}, who investigated radiative GRMHD simulations with the M1 closure run with the \texttt{KORAL} code \citep{Sadowski2013MNRAS.429.3533S}, post-processed using the \texttt{HEROIC} code \citep{Narayan2016MNRAS.457..608N}. In the current context, the main difference between \texttt{HEROIC} and our post-processing is our use of 3D Monte Carlo calculations, instead of solving the Kompaneyets equation. One of the simulations in \citet{Wielgus2022MNRAS.514..780W} had $M=10\;\msun$ and $\mdot=0.9$ (dashed line in their Fig. 5), which is close enough to our assumed $\mdot$ as to provide a good point for comparison, although we note that they had $a=0$. Their spectra share two similarities with ours, namely the energy of the peak and the fact that the spectra are broader than classical disks (their Fig. 6). On the other hand, above the peak, their spectra fall as a power-law rather than an exponential, which is very different from the behavior that we find (Fig. \ref{fig:spectra}). In addition they do not find a soft power law at $\sim 30$ keV for any of their simulations, although they do not specify the initial magnetic field geometry, so this result may be consistent.

\section{Conclusion} \label{sec:conclusion}

In this paper, we have made the first detailed prediction of the radiated spectrum and polarization properties to be expected from matter accreting onto black holes, given the results of a GRMHD simulation that includes genuine radiation transfer and radiation forces.   Four simulations were considered, all having a black hole mass of $10M_\odot$ and accretion rates in Eddington units slightly under unity.  They differed from one another in black hole spin, magnetic field topology, and, by a small amount, in accretion rate.

In all cases, the internal radiation forces were great enough to puff up the inner disk so that the photosphere has a roughly conical shape with an opening angle $\sim 45^\circ$.  This shape underlies a number of our most important findings:

\begin{itemize}

\item For all four cases, the shape of the observed spectrum is nearly independent of viewing angle, but its luminosity is strongly limb-darkened---$dL/d\Omega$ viewed from $60^\circ$ off-axis is $0.1 - 0.2 \times$ the apparent luminosity viewed face-on.  Without a constraint on inclination, this means the total luminosity is unknown up to a factor $\sim 5 - 10$.   An immediate consequence is a blurring of the distinction between high-luminosity X-ray binaries and low-luminosity Ultra-Luminous X-ray sources.

\item Likewise for all four cases, the spectrum is dominated by a strongly Compton-broadened thermal component, as is often observed in both XRBs and ULXs.  The broadening primarily  occurs in a hot, thoroughly ionized, and Compton-thick layer separating the thermalization surface deep inside the disk from the corona.  Hard X-ray emission is strongly suppressed because the electron temperature in the coronal region within the cone is kept low by a seed photon density raised by the cone's geometric constraint on photon escape.

\item Surprisingly, the topology of the magnetic field imprints two signatures, one in the spectrum and one in the polarization.  Dipolar magnetic topology leads to a steep power-law component in the spectrum, whereas quadrupolar magnetic topology does not; dipolar magnetic topology is associated with a polarization degree $\lesssim 4\%$, whereas quadrupolar magnetic topology supports polarization degrees up to $\simeq 20\%$.  Thus, it may be possible to determine the underlying magnetic field topology in the disks around stellar-mass black holes accreting at near-Eddington rates.

\item The dipolar spectrum resembles that of the soft state in X-ray binaries, while the quadrupolar spectrum resembles that of the ultra-soft state; while spectral state transitions are thought to be mainly driven by accretion rate changes, we now suggest that the spectral state may be in part a consequence of magnetic topology.

\end{itemize}

\begin{center}  \label{Sec:ack}
    \textbf{Acknowledgments}
\end{center}

CN thanks Shane W. Davis and James M. Stone for invaluable discussions. 
This work was partially supported by NSF Grant AST-2009260 and NASA TCAN grant 80NSSC24K0100.

\bibliography{references}{}
\bibliographystyle{aasjournal}

\begin{figure*}
\includegraphics[width=\linewidth]{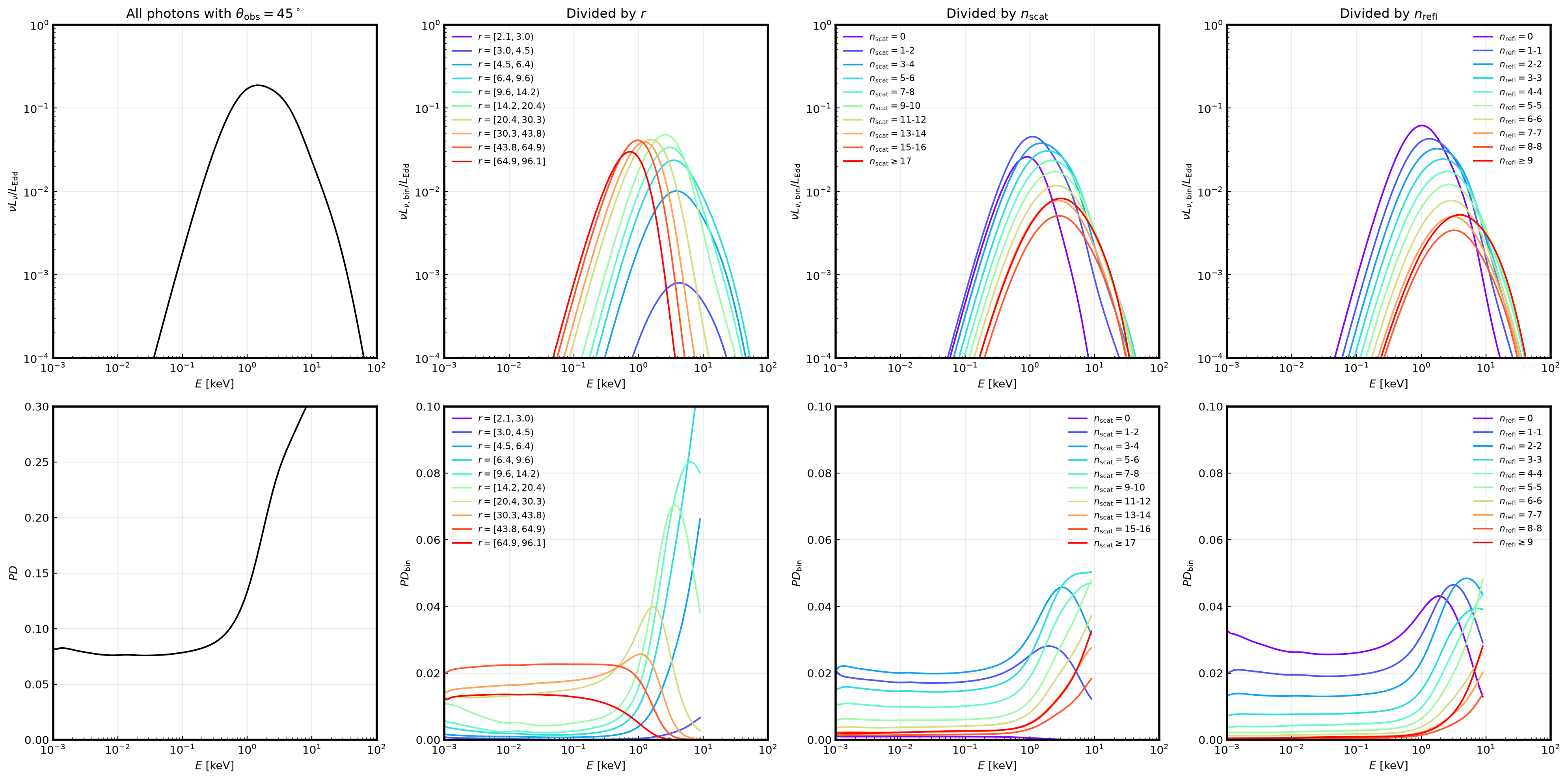}
    \caption{First snapshot of the E09-a3-DL$^*$ simulation, showing spectral luminosity and polarization degree for viewers at $\theta=45^\circ$. Different columns show different decompositions of the total. }
    \label{fig:AppA1}
\end{figure*}

\begin{figure*}
\includegraphics[width=\linewidth]{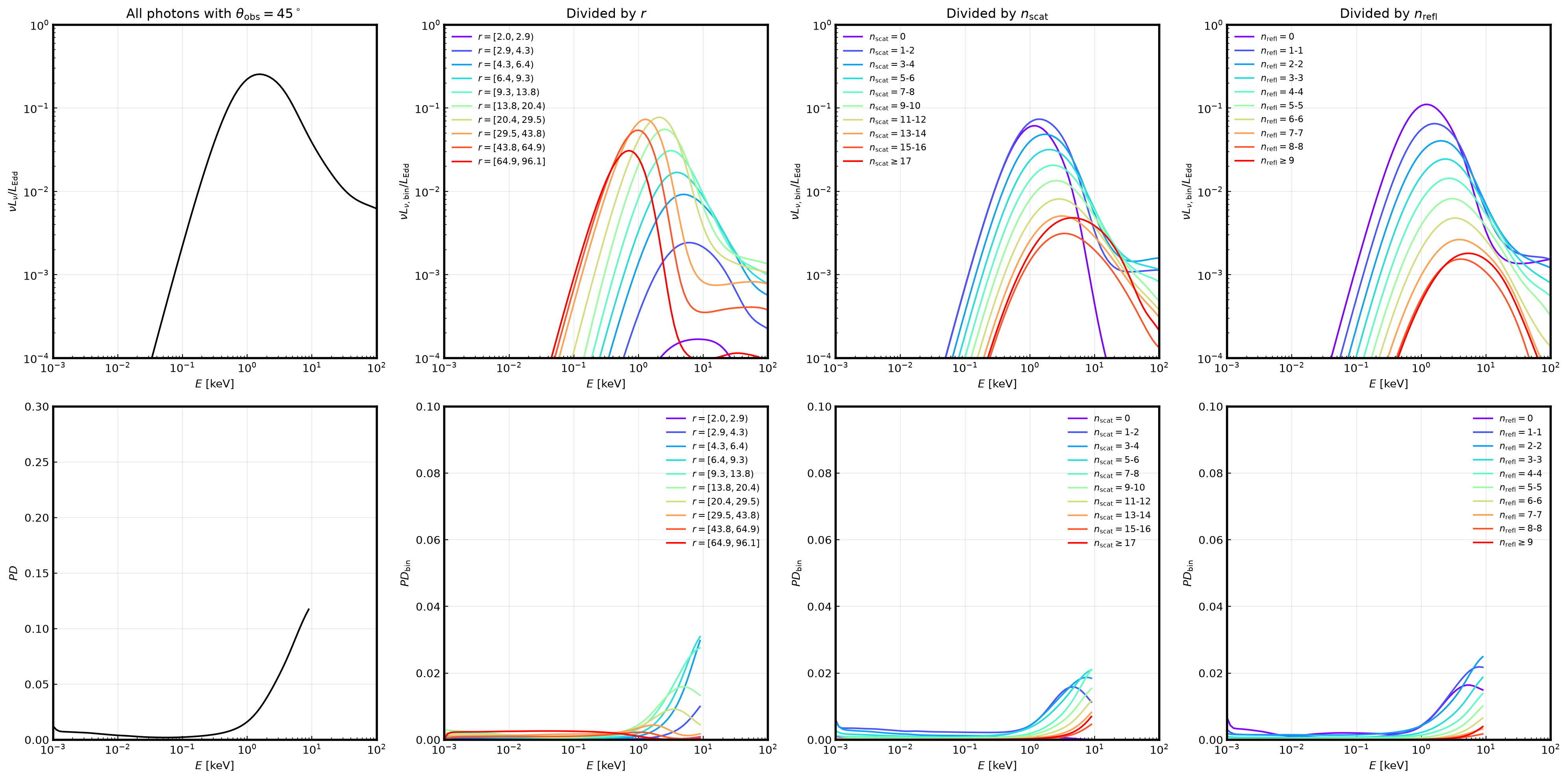}
    \caption{First snapshot of the E08−a3 simulation, showing spectral luminosity and polarization degree for viewers at $\theta=45^\circ$. Different columns show different decompositions of the total.}
    \label{fig:AppA2}
\end{figure*}

\begin{center}  \label{Sec:ack}
    \textbf{Appendix A: Tracking individual photon packets}
\end{center}

In this Section, we rerun two of our calculations while writing out additional information for each photon packet which escapes to a distant observer (10-100 million packets). This includes the energy dependent Stokes parameters in the observer frame, the location of emission, the angle of escape, the number of scatterings, and the number of reflections. This enables us to decompose the total spectrum by each of these quantities. 

For the first snapshot of the E09-a3-DL$^*$ simulation, Fig. \ref{fig:AppA1} shows the spectral luminosity (upper row) and the spectral polarization degree (lower row). The first column shows the total luminosity/PD observed at $\theta=45^\circ$, the second column shows these two quantities decomposed by photon packet emission radius, the third column by photon packet scattering number, and the fourth column by photon packet reflection number. 
 In the lower row, the first column shows the $PD$ defined in Eq. \ref{Eq:PD}, but the subsequent columns show:
\begin{equation}
    \label{Eq:PD_bin}
    PD_{\rm bin} = \sqrt{\bigg(\frac{Q_{\rm bin}}{I_{\rm total}}\bigg)^2 + \bigg(\frac{U_{\rm bin}}{I_{\rm total}}\bigg)^2}
\end{equation}
which shows the relative importance of each bin in contributing to the total $PD$.
Fig. \ref{fig:AppA2} is identical but for the first snapshot of the E08−a3 simulation. In both figures, we show the $PD$ only below $10$ keV as it is unconverged above 30 keV for the number of photon packets which we use in this paper. 

\end{CJK*}
\end{document}